\documentclass[a4paper,11pt]{article}
\pdfoutput=1

\usepackage[utf8]{inputenc}
\usepackage{jheppub}
\usepackage[shortlabels]{enumitem}
\usepackage{amssymb,amsmath,amsbsy,amsthm,mathtools, physics}
\usepackage{braket}
\usepackage{tikz}
\usetikzlibrary{positioning,arrows.meta,fit}
\usepackage{soul}

\theoremstyle{remark}

\usepackage{graphicx,color}
\usepackage{multirow}
\usepackage{booktabs}
\usepackage{hyperref}
\usepackage{subcaption}
\usepackage{tikz}
\usetikzlibrary{arrows.meta,positioning,calc,fit,backgrounds}
\usepackage{tcolorbox}
\tcbuselibrary{skins,breakable}
\definecolor{ink}{HTML}{1B3A57}
\definecolor{accent}{HTML}{0B7A75}
\definecolor{warm}{HTML}{B5532A}
\definecolor{muted}{HTML}{5E6B78}
\definecolor{pale}{HTML}{F1F6F7}
\definecolor{palewarm}{HTML}{FBF2EC}

\newcommand{\mE}{\mathcal{E}}
\newcommand{\mF}{\mathcal{F}}
\newcommand{\mH}{\mathcal{H}}

\newcommand{\mbC}{\mathbb{C}}

\newcommand{\ep}{\epsilon}

\title{Adapting Quantum Codes to New Errors}

\author[a,b]{Ning Bao}
\author[a,c]{Christian Ferko}
\author[a]{Jacob March}

\affiliation[a]{Department of Physics, Northeastern University, Boston, MA, 02115, USA}
\affiliation[b]{Computational Science Initiative, Brookhaven National Laboratory, Upton, NY 11973 USA}
\affiliation[c]{The NSF Institute for Artificial Intelligence and Fundamental Interactions}

\emailAdd{ningbao75@gmail.com}
\emailAdd{c.ferko@northeastern.edu}
\emailAdd{j.march@northeastern.edu}

\abstract{
    Quantum error correcting codes are typically designed to correct
    arbitrary errors acting on up to a specified number of qubits,
    a requirement which limits their rate via the quantum Singleton
    bound. In practice, however, only a few specific multi-qubit
    errors may occur frequently enough to warrant correction, and
    new ones may become important as a device is characterized and
    improved. We present an algorithm that adapts an existing quantum
    error correcting code to correct additional, possibly non-Pauli,
    errors while seeking to minimize the number of added physical
    qubits. We use machine learning to rank several specialized code
    construction procedures, with direct minimization of the
    Knill-Laflamme loss as a fallback. On a benchmark of 110
    problems involving up to 32 physical qubits, our algorithm
    solves an average of 96.7 problems within five minutes per
    problem, compared with 80.0 for the strongest of three
    competing approaches.
}

\makeatletter
\gdef\@fpheader{}
\makeatother

\begin{document}

\maketitle

\section{Introduction}

Quantum error correction is widely regarded as a prerequisite for large-scale fault-tolerant quantum computation. 
A quantum code protects logical information by encoding it in a larger physical system so that physical errors can be undone without disturbing the encoded state \cite{Shor_1995_scheme,Steane_1996_codes,Knill_1997}.
Codes are usually characterized by their distance $d$.
A code of distance $d$ corrects every error that acts on at most $t=\lfloor{(d-1)/2\rfloor}$ qubits.
This guarantee is expensive.
The quantum Singleton bound, $\log_2 K \le n-2(d-1)$ for a code with $K$ code states on $n$ qubits \cite{Knill_1997,Rains_1999_nonbinary}, limits the rate $\frac{\log_2K}{n}$ of every code of distance $d$ precisely because such a code must detect every error on up to $d-1$ qubits. 

A real device does not make every such error.
Its dominant errors are specific ones, such as dephasing and relaxation on each qubit, crosstalk between physically coupled pairs, and coherent pulses that touch several qubits at once. 
Device characterization describes noise in these terms, for example as a sparse Pauli-Lindblad model on coupled pairs~\cite{vandenBerg_2023} or as crosstalk between specific qubits~\cite{Rudinger_2021_crosstalk,Sarovar_2020_crosstalk}.
The error list also changes.
Errors that were negligible become dominant as others are suppressed, and characterization uncovers errors that were not modeled~\cite{Harper_2020_learning,McEwen_2022_cosmic}. 
A team that already runs a code then needs a code that corrects the new errors as well as the old ones, with as few physical qubits as possible.
For a fixed number of code states $K$, this keeps the rate $\log_2 K /n$ as high as it can be.

Tailoring codes to the errors of a device is an old idea~\cite{Chuang_1997_bosonic,Leung_1997,Vatan_1997_burst}, and it has been pursued along two different approaches.
The first, to which this paper belongs, fixes a restricted set of errors and asks for codes that correct every error in it.
Examples include codes for spatially correlated burst errors \cite{Vatan_1997_burst}, the variational search of VarQEC, which treats collective amplitude damping of neighboring qubits on a ring and $ZZ$ crosstalk on several connectivity graphs~\cite{Cao_2022_VarQEC}, and, most recently, a general formulation of stabilizer code design as a Boolean satisfiability (SAT) problem \cite{DalFavero:2026tcn}.
The second approach is via approximate channel-adapted error correction.
Here the correction conditions are loosened to be satisfied within some tolerance and the code is optimized for the fidelity of one channel at one noise strength. 
Examples of this approach include the four-qubit amplitude-damping code \cite{Leung_1997}, a systematic channel-adapted approach in \cite{Fletcher_2007}, and more recent variational methods to adapt a known code to a device's noise \cite{Shao_2026_VGQEC, Guatto_2025_BRAVE}.

Machine learning entered quantum error correction mostly through decoding, beginning with neural decoders for topological codes~\cite{Torlai_2017}, and it has since been used to design codes and recovery procedures.
Reinforcement-learning agents have discovered error-correction strategies with feedback~\cite{Fosel_2018}, adapted surface codes to correlated and inhomogeneous noise~\cite{Nautrup_2019}, and found codes together with their encoders for noise of varying bias~\cite{Olle_2024_noiseaware}. 
Variational algorithms have learned device-tailored encoders and recoveries~\cite{Johnson_2017_QVECTOR}.
For codes that satisfy the Knill-Laflamme conditions on a given error list, numerical searches parametrize the code by a variational circuit~\cite{Cao_2022_VarQEC} or optimize the code basis directly on a Stiefel manifold~\cite{Du_2025_KLcoeff,Zhang_2025_transversal,Casanova_2024_Riemannian}.

In this work, we present an algorithm for adapting a code to new errors. Given an existing code, the old error set it corrects and a set of new errors, it searches for a code that corrects both.
It tries to add as few physical qubits as possible.
We call it DEMOGORQEN (DMGQN), short for DEsign via MOdel-Guided ORbit search for Quantum ENcoders. 
The algorithm consists of several procedures that exploit structure in the code or in the errors (see Fig.~\ref{fig:schematic-algo}).
A router chooses among them by examining the input (old/new errors and original code).
The fallback procedure, reserved for the case where the others fail, minimizes the violation of the Knill-Laflamme conditions directly.
It takes several starting points that are informed by the other procedures and uses an adaptive scheduler that moves compute towards the starts that make progress.
Every output is checked against the full Knill-Laflamme conditions on the combined error set, and a pass then tries to find a code with fewer physical qubits and thus an improved rate. The DEMOGORQEN implementation, fitted router, benchmark problems, comparison code and trial records are available at \url{https://github.com/cferko/DMGQN}.

We test DMGQN on a benchmark of 110 problems in eleven families, eight of which are motivated by errors that arise on hardware.
Averaged over three runs with different random seeds, DMGQN finds verified codes for 96.7 of them within five minutes per problem.
The Stiefel-manifold search of~\cite{Du_2025_KLcoeff} solves 72.7 and the circuit search of VarQEC~\cite{Cao_2022_VarQEC} solves 41.3.
Over the problems that each method solves, the median time is 0.26~s for DMGQN, against 2.3~s for the Stiefel search and 60~s for the circuit search.
The SAT-based design of stabilizer codes~\cite{DalFavero:2026tcn} solves 80 problems and is the stronger method on Pauli errors.
On the 92 problems to which all four methods apply, DMGQN solves 79.7 and SAT solves 79.
SAT solves none of the problems whose errors act on many qubits at once and expand into many Pauli terms, and on these DMGQN solves 19 of 20 problems.

Our work is complementary to the SAT framework of~\cite{DalFavero:2026tcn}. 
Like our algorithm, its code extension starts from an existing code. It adds qubits and checks to a stabilizer code so that an enlarged set of Pauli errors becomes correctable, while keeping the original checks on the original qubits.
Our algorithm addresses a less constrained version of this problem, for general codes and non-Pauli error sets, which a formulation in terms of Pauli strings does not express.
It requires only that the new code correct the old errors as well as the new ones, and it is free to change the code itself.

The paper is organized as follows. 
In Sec.~\ref{sec:setting} we state the problem of adapting a code to new errors and describe where these new errors may come from.
In Sec.~\ref{sec:algorithm} we describe the router and structural procedures, and the fallback minimization. 
In Sec.~\ref{sec:results} we compare the algorithm with a Stiefel-manifold search, a circuit search and a SAT-based design of stabilizer codes on a benchmark of 110 problems.
Finally, in Sec.~\ref{sec:discussion} we discuss the limitations of the algorithm and directions for future work.
Appendix \ref{app:implementation} gives further details about the implementation of our algorithm and Appendix \ref{app:benchmark} lists and motivates the error set families used in Sec.~\ref{sec:results}.

\section{Adapting a code to new errors}\label{sec:setting}

A code with $K$ code states on $n$ qubits is the image of an isometry $V: \mbC^K \to (\mbC^2)^{\otimes n}$, whose columns form an orthonormal basis of the code space.
We write $((n,K,d))$ for a code of distance $d$, and $[[n,k,d]]$ for a stabilizer code, which has $K = 2^k$.
The code corrects an error set $\mE = \{E_1, \ldots, E_M\}$ if and only if the Knill-Laflamme conditions, 
\begin{equation}
    V^\dagger E_a^\dagger E_b V = \alpha_{ab}I \, , \qquad 1 \leq a, b \leq M \, ,
    \label{eq:KN}
\end{equation}
hold for some Hermitian matrix $\alpha$ \cite{Knill_1997}.

Two properties of~\eqref{eq:KN} shape the problem of adapting a code to new errors.
First, the left side is conjugate-linear in $E_a$ and linear in $E_b$.
Thus, for exact correction, only the span of $\mE$ matters and we may replace the list by any basis of that span.
Replacing a coherent sum $A+B$ by two separate errors $A$ and $B$ can enlarge the span and impose additional conditions.
Second, the conditions couple all pairs of errors.
When the error set is enlarged, the products of old and new errors, $E_\text{old}^\dagger F_\text{new}$, must satisfy them as well. 
Correcting the old errors and the new errors separately is therefore not enough, because a cross term can act as a logical operator on the code space. For example, the three-qubit repetition code corrects $\{ I , X_1 \}$ and $\{ I, X_2 X_3 \}$ separately. It cannot correct their union, since
\begin{align}
    X_1 \ket{000} = X_2 X_3 \ket{111} \, .
\end{align}
The same corrupted state can therefore arise from two different logical states, making recovery impossible.

\subsection{Problem statement}\label{sec:statement}

The input is an existing code $V_0$ on $n_0$ qubits with $K$ code states, the old error set $\mE_\text{init}$ that it corrects, a set of new errors, and a range of allowed numbers $m$ of additional physical qubits.
For each $m$, the new list $\mF_m$ contains the new errors together with the errors on the added qubits, and the error set to correct on $n_0 +m$ qubits is 
\begin{equation}
    \mE_m = \{E \otimes I_{2^m}: E \in \mE_\text{init}\} \cup \mF_m \, .
\end{equation}
A solution then is a code on $n_0 + m$ qubits that satisfies~\eqref{eq:KN} for every ordered pair in $\mE_m$, including new cross terms between old and new errors. 
Because $\mE_\text{init}$ is part of the error set $\mE_m$, the new code continues to correct them, which is what is meant by the adapted code retaining its old protection.
Note that we do not require the new code to share checks, an encoding circuit, or a layout of qubits with $V_0$. 
The existing code enters the problem through the errors that it corrects, and most procedures of the algorithm start from it.
The algorithm first looks for a solution within the allowed range of $m$ and then tries to reduce $m$ to limit the required hardware overhead.

\subsection{Standards of correctness and success}
\label{sec:success}

A numerical limitation we face is that a floating-point array almost never satisfies~\eqref{eq:KN}
exactly, so the framework takes as input a tolerance within which the conditions must hold.
For this we require that~\eqref{eq:KN} is satisfied on all ordered pairs of the combined error set to within a fixed tolerance $\ep$. 
We measure the violation by the residual 
\begin{equation}\label{eq:residual}
    r = \max_{a,b} ||V^\dagger E_a^\dagger E_bV - \alpha_{ab}I_K||, \qquad \alpha_{ab} = \frac{1}{K}\text{tr} (V^\dagger E_a^\dagger E_bV),
\end{equation}
where the norm is the spectral norm and every error is first rescaled to unit spectral norm.
We accept a code when $r\le\ep$ and its columns are orthonormal to within $\ep$, and we use $\ep = 10^{-8}$ unless otherwise stated.
Codes on more than 22 qubits are given as Clifford encoding circuits and are checked in that form.
This criterion of success will be used for every method we compare against. 

A problem counts as solved when a verified code is found within the time limit.
A failure therefore does not rule out the possibility that larger compute or a longer timeout would succeed. 
We report the success rate, the runtime of successful problems, the mean capped runtime with each failure counted at the full limit, and the number $m$ of added qubits. 
Since $K$ is held fixed, fewer added qubits means a higher rate $\log_2 K / (n_0 + m)$. 
As with the failures, the smallest $m$ found is not a proven minimum. 
We compare methods by the number of qubits that they add on the same problems, and we do not compare the resulting rates with those of codes that correct every error up to some weight.

\subsection{Adding new errors}

New errors can be identified via measurement of hardware.
This is done via device characterization, often resulting in a sparse Pauli-Lindblad model, which assigns a coefficient $\lambda_k$ to each of a list of one- and two-qubit Pauli operators $P_k$ on connected qubits so that each $P_k$ occurs independently with probability $\approx \lambda_k$ per layer \cite{vandenBerg_2023}.
We can also consider simpler theoretical errors that are provably missed by standard codes; hook errors, which syndrome-extraction circuits spread onto several qubits, are one example.

In either case, new errors tend to arrive one after another. 
Adding the terms of a device model in order of probability, or the hook errors of one circuit after another, turns the problem into a sequence in which each adapted code is the starting point of the next problem.
Adapting codes to follow a device in this way has precedents~\cite{Nautrup_2019,Guatto_2025_BRAVE}.
We do not study such sequences here, and every problem in Sec.~\ref{sec:results} adds its new errors in a single step.

\section{The adaptation algorithm}\label{sec:algorithm}

\begin{figure}[t]
    \centering
    \begin{tikzpicture}[
          box/.style={draw=ink!40, fill=pale, rounded corners=4pt, line width=0.6pt, align=center, font=\small, inner xsep=4pt, inner ysep=7pt},
          back/.style={box, draw=warm!50, fill=palewarm},
          arr/.style={-{Latex[length=2.4mm]}, line width=0.9pt, draw=ink!70},
          feed/.style={arr, dashed, draw=warm, rounded corners=3pt},
          node distance=5mm and 8mm
          ]
        \newcommand{\ftitle}[1]{{\sffamily\bfseries\color{ink}#1}}
        \newcommand{\fdesc}[1]{{\footnotesize\color{muted}#1}}
        \node[box, text width=0.4\textwidth] (in) {\ftitle{Input}\\ \fdesc{existing code, old and new
          errors}};
        \node[box, text width=0.4\textwidth, below=of in] (router) {\ftitle{Router}\\ \fdesc{ranks
          the procedures that apply}};
        \node[box, text width=0.4\textwidth, below=of router] (proc) {\ftitle{Structural
          procedures}};
        \node[box, text width=0.4\textwidth, below=of proc] (check) {\ftitle{Full Knill--Laflamme
          check}};
        \node[box, text width=0.4\textwidth, below=of check] (reduce) {\ftitle{Size reduction}};
        \node[back, text width=0.28\textwidth, right=12mm of proc] (fall) {\ftitle{Fallback}\\
          \fdesc{direct minimization of the\\ Knill--Laflamme violation}};
        \draw[arr] (in) -- (router);
        \draw[arr] (router) -- (proc);
        \draw[arr] (proc) -- (check);
        \draw[arr] (check) -- (reduce);
        \draw[arr] (proc.east) -- node[above, font=\footnotesize\itshape, text=muted]{fail}
          (fall.west);
        \draw[arr] (fall.south) |- (check.east);
        \draw[feed] (reduce.west) -- ++(-10mm,0) |- node[pos=0.25, left,
          font=\footnotesize\itshape, text=warm, align=right]{next\\ errors} (in.west);
    \end{tikzpicture}
    \caption{
        Outline of the adaptation algorithm. 
        The router ranks the structural procedures that apply, and a direct minimization of the Knill-Laflamme violation takes over if they fail. 
        Every candidate is checked against the full Knill-Laflamme conditions before a final pass tries to remove physical qubits.
        The dashed arrow indicates that the adapted code can serve as the existing code when the next errors arrive.
    }
\label{fig:schematic-algo}
\end{figure}
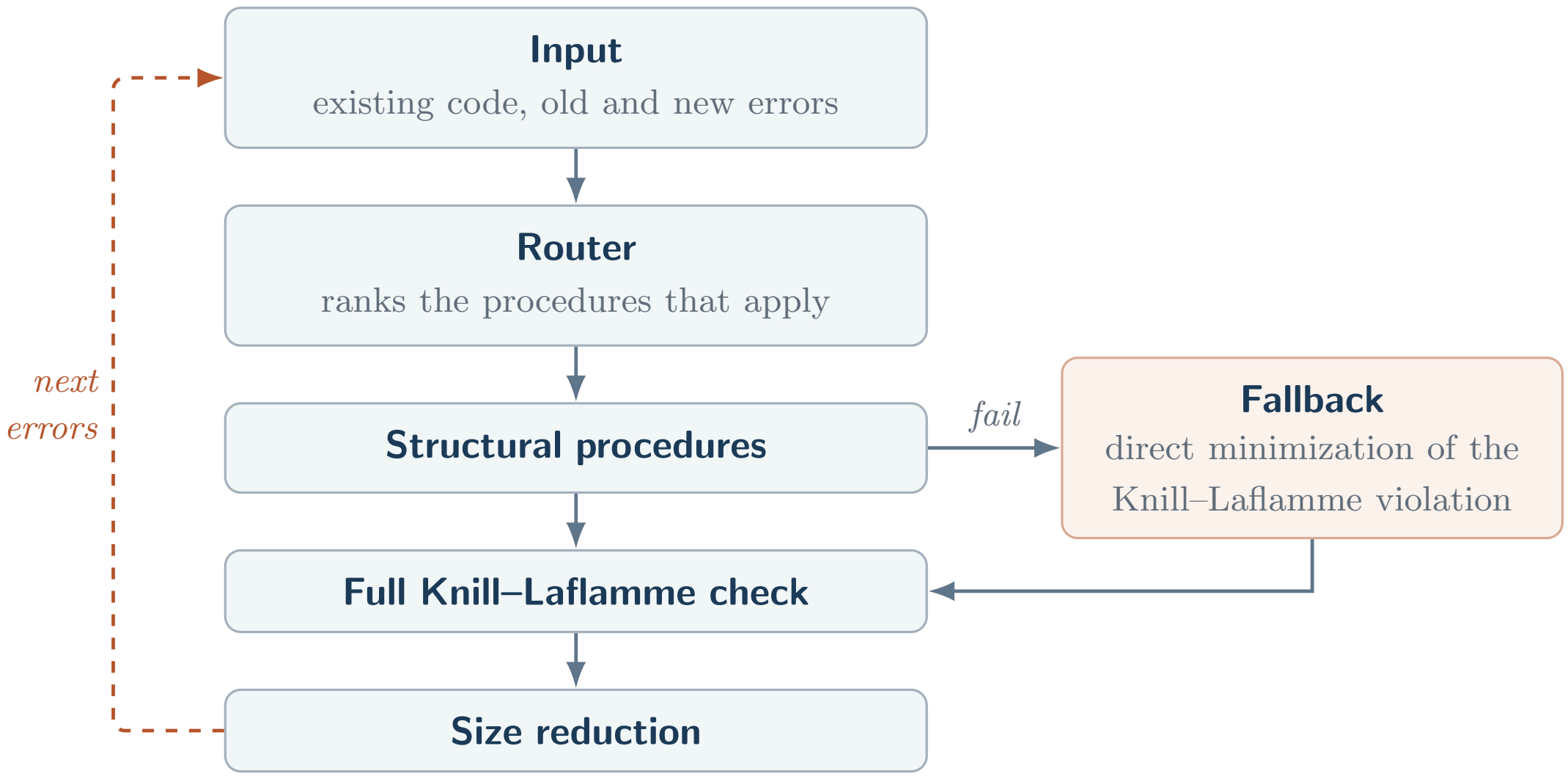

Figure~\ref{fig:schematic-algo} summarizes our algorithm.
It tries several specialized procedures depending on the problem's structure, as no single procedure adapts every code quickly, but many problems have exploitable structure. 

\subsection{The router and structural procedures}

Our algorithm employs eleven procedures, described in detail in Appendix \ref{app:implementation}. When applicable, it first tries permuting the physical qubits and changing their local bases (Method 1, which we refer to as ``fixed-orbit transformations''), followed by moving some of the code qubits to newly added sites (Method 2, called ``wire relocation''). If neither succeeds, then the router decides in which order to try the remaining procedures.
To do so, the router uses features $x$ of the problem, such as the number of qubits and of code states, the sparsity of the errors, and whether sampled products of the errors commute.
For each procedure with sufficient training data, we fit a regularized exponential survival model using the running times of previous trials.
Let $T_j$ denote the time taken by procedure $j$ to find a verified code.
The predicted probability of success within time $t$ is
\begin{align}
    \Pr(T_j \leq t \mid x) = 1 - e^{- h_j(x)t} \, ,
\end{align}
where $h_j(x)$ is the fitted rate. A trial stopped after $t$ seconds without success tells us only that $T_j>t$. We include such trials in the fit as ``right-censored'' observations, which means that each contributes a factor $\Pr(T_j > t \mid x) = e^{-h_j(x)t}$ to the likelihood, accounting for the fact that the procedure has not yet succeeded by time $t$.

The router combines these predictions with estimates based on specified rules, which we call structural priors.
In the model distributed with DMGQN, procedures 4, 6, 7 and 8 use fitted predictions when available, while procedures 3 and 5 rely on the structural priors alone.
The router generally favors procedures with a high estimated probability of success per unit time.
Note that, although procedures 9 and 10 can produce valid codes themselves, they run inside of procedure 11 and in practice are primarily useful for supplying starting points for the direct minimization fallback discussed in the following section.

\subsection{Direct Knill-Laflamme minimization}

If the procedures discussed above fail, the eleventh procedure minimizes the violation of the Knill-Laflamme conditions over all isometries $V$ on the allowed number of qubits.  Its loss function is
\begin{equation}
    L(V) = \frac{1}{KM^2} \sum_{a,b} \norm{V^\dagger E_a^\dagger E_b V - \frac{1}{K} \text{tr}(V^\dagger E_a^\dagger E_b V) I_K}_F^2 \, ,
\end{equation}
where $M=|\mE_m|$, the sum runs over all $M^2$ ordered pairs of normalized errors, and $\|B\|_F^2=\sum_{i,j}|B_{ij}|^2$.

The router described above chooses among different procedures for constructing a code. Within procedure 11, a separate scheduler allocates time among searches that minimize the same loss from different starting points, some of which are proposed by the preceding heuristics. After short initial trials, the scheduler favors searches that have recently achieved a large decrease in $\log L$ per unit time. Unlike the residual $r$ of the acceptance test \eqref{eq:residual}, which takes the worst pair in the spectral norm, $L$ averages the squared violation over all pairs, which makes it differentiable and suited to gradient methods. Note that a small $L$ bounds $r$ only loosely, as $r\le M\sqrt{KL}$, so a code found by the minimization must still pass the acceptance test; Appendix~\ref{app:implementation} gives further details.

\section{Results}\label{sec:results}

We test DMGQN on a benchmark of 110 problems, arranged in eleven families of ten problems each according to the structure of the new error, and compiled in Table~\ref{tab:comparison}.
Each problem gives an existing code, the errors that it already corrects, a set of new errors which it cannot correct together with the old errors, and the number of qubits that may be added. 
The first eight of these families, from hook errors through global dephasing, are motivated by modeling errors that arise on hardware. 
The ninth family consisting of random Pauli and Haar-random errors has no structure motivated by hardware and serves as a control.
The tenth and eleventh families are built around structure that our methods are designed to exploit.
They show what the algorithm can reach when that structure is present, and the counts on them say little about how the methods compare.
We describe every family in Appendix~\ref{app:benchmark}.

We compare with three other methods. 
The first is the Stiefel-manifold search introduced in~\cite{Du_2025_KLcoeff}, as implemented in the \texttt{VarQECUnitary} class of numqi~\cite{numqi}, which we refer to as the Stiefel search.
The second is the circuit search of VarQEC~\cite{Cao_2022_VarQEC}, as implemented in the \texttt{VarQEC} class of numqi, which minimizes the same loss over the angles of a parametrized encoding circuit.
The third is the SAT framework for stabilizer code design of~\cite{DalFavero:2026tcn}, which we refer to as SAT.
SAT accepts only Pauli errors, so we expand every non-Pauli error into its Pauli terms and ask for a stabilizer code that corrects each term.
This is a stronger requirement than correcting the error itself, since a code can correct a sum of Paulis without correcting its terms one by one, but it is the only way to give non-Pauli errors to SAT.
For a fair comparison we start the Stiefel search near the existing code, as DMGQN does.
The circuit search and SAT start from scratch, since in our trial runs starting them from the existing code was over-constraining and detrimental.
All four methods received the same problems and a five-minute limit per problem, and every code that any of them returned was verified by the same independent acceptance test~\eqref{eq:residual}.

We ran every method three times with different random seeds, and unless stated otherwise every number below is a mean over these three runs.
The success rates are compiled in Table~\ref{tab:comparison}. DMGQN solves 96.7 out of the 110 problems, against 80.0 for SAT, 72.7 for the Stiefel search, and 41.3 for the circuit search.
DMGQN solves 24.0 problems that SAT does not while SAT solves 7.3 that DMGQN does not, 5.3 of which are in the $ZZ$ crosstalk family.
Most of the difference between DMGQN and SAT comes from three families.
SAT solves no problem in either dephasing family, as we discuss below, and the large Clifford codes are built around structure that Method 5 exploits. On the 92 problems to which all four methods apply, DMGQN solves 79.7 and SAT solves 79.
Relative to the other methods, DMGQN solves 25.7 problems that the Stiefel search does not and 57.0 that the circuit search does not, while each of these searches solves only 1.7 problems that DMGQN misses, all of which SAT solves as well.
Six problems are solved by no method in any of the runs.
Since $K$ is fixed in each problem, we compare the sizes of the codes by the number of added qubits with fewer added qubits resulting in a higher rate.
On the problems that both methods solve, DMGQN adds 0.16 qubits on average against 0.26 for the Stiefel search, 0.17 against 0.47 for the circuit search, and 0.12 against 0.11 for SAT.

Now comparing time, in averages over problems we count every failure at the five-minute limit, but we do not include runs that could not have succeeded.
These are the runs on problems that are too large for a method to run and, for SAT, the two runs in which the solver proved that no stabilizer code corrects the Pauli terms of the errors.
The runs of SAT on global dephasing reach the limit without finding a code and count as failures.
With this convention the mean time per problem is 46.3~s for DMGQN, 67.2~s for SAT, 115.5~s for the Stiefel search and 219.6~s for the circuit search.
On the 94 problems that count for SAT, the mean time of DMGQN is 43.0~s.
Over solved problems, the median time is 0.26~s for DMGQN, 3.8~s for SAT, 2.3~s for the Stiefel search and 60~s for the circuit search.
Most of this speed comes from Method 1, which tries rewired and re-oriented copies of the old code (see Appendix~\ref{app:rearrange}).
In a single run with Method 1 switched off, DMGQN solves 96 problems, as many as the full algorithm with the same seed, and its median time rises from 0.32~s to 2.1~s.

\begin{table}[h]
    \centering
    \caption{
        Mean number of problems solved within the five-minute limit in each family over three runs with different random seeds, for DMGQN, the Stiefel-manifold search of~\cite{Du_2025_KLcoeff} in its \texttt{VarQECUnitary} implementation in numqi~\cite{numqi} (Stiefel), the circuit search of VarQEC~\cite{Cao_2022_VarQEC} in its \texttt{VarQEC} implementation in numqi~\cite{numqi} (Circuit) and the design of stabilizer codes with the SAT solver of~\cite{DalFavero:2026tcn} (SAT).
        Problems that are too large for a method, or outside its input class, count as unsolved.
        In the last row, $\pm$ gives the sample standard deviation of the total over the three runs.
        We compare the times of the methods in the text, and the details of the benchmark can be found in Appendix~\ref{app:benchmark}.
    }
    \label{tab:comparison}
    \small
    \begin{tabular}{lcccc}
        \toprule
        & \multicolumn{4}{c}{Mean number solved (out of 10 problems)} \\
        \cmidrule(lr){2-5}

        Error Family                   & DMGQN & Stiefel~\cite{Du_2025_KLcoeff,numqi} & Circuit~\cite{Cao_2022_VarQEC,numqi} & SAT~\cite{DalFavero:2026tcn} \\

        \midrule
        Hook errors                    & 10.0  & 9.0  & 4.0  & 10.0  \\
        $ZZ$ crosstalk                 & 4.7   & 3.3  & 4.0  & 10.0  \\
        Correlated two-qubit faults    & 9.7   & 9.3  & 8.3  & 10.0  \\
        Coherent two-qubit gate errors & 10.0  & 9.0  & 1.7  & 10.0  \\
        Amplitude damping              & 10.0  & 9.0  & 4.0  & 10.0  \\
        Pauli-combination errors       & 8.3   & 8.3  & 5.7  & 8.0  \\
        Device noise models            & 10.0  & 10.0 & 6.7  & 10.0  \\
        Global dephasing               & 9.0   & 3.7  & 3.3  & 0.0  \\
        Random Pauli and Haar errors   & 5.0   & 5.0  & 2.7  & 5.0  \\
        Dephasing on groups of levels  & 10.0  & 2.3  & 0.0  & 0.0  \\
        Large Clifford codes           & 10.0  & 3.7  & 1.0  & 7.0  \\

        \midrule
        All (out of 110)               & $96.7 \pm 0.6$  & $72.7 \pm 2.9$  & $41.3 \pm 2.1$  & $80.0 \pm 0.0$  \\
        \bottomrule
    \end{tabular}
\end{table}

We repeated single runs with $\ep = 10^{-6}/10^{-8}/10^{-10}$ where DMGQN solved 99/96/95 problems respectively, the Stiefel search 78/71/70 and the circuit search 46/39/36. The codes that SAT returns are exact stabilizer codes and so its results do not vary with $\ep$.
A looser tolerance admits codes that satisfy the Knill-Laflamme conditions only approximately, which is a different problem from the one we study.

The error families also show where each method is strong. 
SAT is the strongest method on Pauli errors.
It solves every problem of hook errors, correlated faults and device noise, and it finds codes for all ten crosstalk problems where DMGQN solves 4.7.
For Pauli errors the SAT formulation is exact within stabilizer codes, so given enough time the solver either finds a code or proves that no stabilizer code of that size exists.
SAT also solves every problem of coherent gate errors and amplitude damping, whose errors expand into a few Pauli terms on one or two qubits.
The Stiefel search does well on small registers, but it solves only 3.3 crosstalk problems and few problems of the last two families, whose registers are larger.
The circuit search solves the fewest problems, and none on more than twelve qubits.
DMGQN solves every problem in six of the eleven families, including every problem of the tenth and eleventh.
For large Clifford codes this is possible because the codes are stored as encoding circuits and the algorithm never builds a dense $2^n\times K$ matrix.
DMGQN solves at least 4.7 problems on average in each family, while each of the other methods solves fewer than four in at least one family.

The two dephasing families illustrate the cost of reducing errors to Paulis.
The number of Pauli terms in an error can grow exponentially with the number of qubits it acts on, whereas the number of conditions \eqref{eq:KN} that DMGQN must satisfy depends only on the number of errors and on $K$.
For dephasing on groups of levels the Pauli expansion is too large for us to run SAT, as it is for the four largest global dephasing problems.
On the other six problems SAT reaches the time limit without finding a code.

In fact, no code with $K > 1$, stabilizer or otherwise, can correct every Pauli term of the global dephasing errors. Again, further details about this family of problems are given in Appendix \ref{app:benchmark}; the relevant error is the first rotation in (\ref{app:global_dephasing}), which takes the form
\begin{align}
    E_1 = e^{-i \theta J_z}
    = \prod_{q=1}^n \left(
        \cos \left( \frac{\theta}{2} \right) I
        - i \sin \left( \frac{\theta}{2} \right) Z_q
    \right) \, .
\end{align}
Since $\theta$ is not a multiple of $\pi$, all $2^n$ strings of $I$'s and $Z$'s appear with nonzero coefficients.
These span all diagonal operators, so \eqref{eq:KN} would require $V^\dagger \ket{x}\bra{x} V = c_x I_K$ for every computational basis state $\ket{x}$.
The left-hand side has rank at most one, so $c_x = 0$ for $K > 1$.
Summing over $x$ gives $V^\dagger V = 0$, a contradiction.

For the original errors, DMGQN finds codes for nine out of ten problems in every run, while the Stiefel and circuit searches solve 3.7 and 3.3 on average, respectively.
It would be interesting to extend the class of errors that the SAT formulation of~\cite{DalFavero:2026tcn} accepts beyond Pauli errors.

\section{Discussion}\label{sec:discussion}

In this work we have presented DMGQN, an algorithm that adapts an existing code to new, possibly non-Pauli, errors while continuing to correct the original errors. 
The algorithm combines a router over structural procedures with a direct minimization of the Knill-Laflamme violation as a fallback, and it checks every candidate against the full Knill-Laflamme conditions on the combined error set.
On a benchmark of 110 problems it found verified codes for 96.7 on average within five minutes each. 
It solves more problems than the Stiefel and circuit searches, and SAT remains the stronger method on Pauli errors.

DMGQN is most useful when the new errors are not Pauli and act on many qubits at once, such as dephasing by a field that every qubit feels. 
For such errors the number of Knill-Laflamme conditions that DMGQN must satisfy depends only on the number of errors and on $K$, while the number of their Pauli terms grows exponentially with the number of qubits they act on.
On the two families of this kind in our benchmark, DMGQN solves 19 out of the 20 problems in every run, while SAT solves none of them.
DMGQN is also useful when the existing code is stored as a Clifford encoding circuit and each new error, written in terms of the circuit's input qubits, acts on only a few of them, since it then reaches sizes of 32 qubits, where a dense array for the code would not fit in memory.

The algorithm does have limitations. 
For example, a failure within the time limit does not rule out the existence of a possible code and the size reduction returns the smallest found code rather than a proven minimum.
Most of the methods in DMGQN also store the code as a dense $2^n \times K$ array, so the required memory grows exponentially with the number of physical qubits $n$.
For Pauli errors, the SAT framework performs better and we view the two methods as complementary.

These limitations suggest several directions for future work. 
One avenue is to compare the rate of found codes to bounds that depend on the error set \cite{Duan_2013_lovasz,Ouyang_2022_LP}, and evaluating them for the error sets of our benchmark would show how far the codes found here are from the best possible.
For non-stabilizer codes found here, the Knill-Laflamme conditions guarantee that a recovery exists but do not give a circuit implementation of it, and variational methods that learn such recovery circuits~\cite{Meyer_2026_VarQEC} could supply one.
The device models in our benchmark are synthetic, and a direct test of this approach would apply it to real error models measured on hardware, such as sparse Pauli-Lindblad models~\cite{vandenBerg_2023}, following a device through a sequence of such models as it is characterized again over time.
The hook errors of our benchmark are also simplified, since they come from the syndrome circuits of the old code and stay fixed during the search, and recomputing them from the circuits of each new code would test the codes against the hooks of their own circuits.

\section*{Acknowledgments}

We acknowledge the ChatGPT and Claude families of language models, which were used in constructing the DMGQN codebase and for assistance in editing this manuscript. The authors take full responsibility for the accuracy of this work, having reviewed, verified, and approved all AI-generated content. We would like to acknowledge useful conversations with Layla Hormozi and Nick Bonesteel. N.\,B. is supported by Northeastern University Department of Physics, Brookhaven National Laboratory, and the U.S. Department of Energy GENESIS grant, AI-Driven Decoding for Next-Generation Topological Codes. C.\,F. is supported by the National Science Foundation under Cooperative Agreement PHY-2019786 (the NSF AI Institute for Artificial Intelligence and Fundamental Interactions). J.\,M. is supported by a graduate research assistantship from Northeastern University.

\appendix 
\section{Implementation details}\label{app:implementation}

In this Appendix, we describe the steps of our algorithm for finding new quantum error correcting codes in somewhat more depth. The algorithm consists of eleven methods, organized into five categories. The first ten of these methods are heuristics or ``shortcuts'' which can sometimes find appropriate QECs quickly, most of them by exploiting additional structure in the problem. The final, eleventh method makes no extra assumptions about the structure of the problem, instead performing a brute-force numerical minimization of a loss function which measures violation of the Knill-Laflamme conditions. This fallback method is completely general, but it has the disadvantages that it can be slow, requires a large amount of memory and is thus limited to relatively small codes, and can become stuck in local minima. The purpose of the heuristics is to avoid performing this costly, dense minimization procedure for inputs that are susceptible to solution by a simpler procedure.

The categories are ordered by how far the new code may depart from the old one, from methods that look for new codes similar to the old code to methods that explore QECs differing more and more from the original code; the order in which the methods actually run is described below. Briefly, the four families of heuristics are:
\begin{enumerate}
    \item \textbf{Rearrange the old code} (Section \ref{app:rearrange}). These shortcuts handle relatively simple cases, where a small modification of the original code can also handle the new errors. Method 1 also tries similar modifications involving the standard five-qubit code.

    \item \textbf{Blend two versions of the old code} (Section \ref{app:blend}). Two of the heuristics add an extra qubit as a label or ``flag'' and store logical states as superpositions of two copies of the old code in a way which can also correct the new errors.

    \item \textbf{Read off the code from the errors} (Section \ref{app:read_off}). When the errors share an exact algebraic structure, such as a common eigenbasis or a symmetry, two of the heuristics write down a code directly, without any search.

    \item \textbf{Search a smaller space} (Section \ref{app:smaller}). Three of the heuristics still search numerically, but they either confine the code to a small family that can be stored compactly or start the search in a promising region.
\end{enumerate}
The last family is the most general, including the fallback Method 11:
\begin{enumerate}[start = 5]
    \item \textbf{Search everything} (Section \ref{app:everything}). These two methods make no assumption about the form of the code and minimize a Knill-Laflamme loss over all isometries. Method 8 first reduces the Knill-Laflamme conditions to an equivalent, equally weighted set of independent conditions, whereas Method 11 minimizes the original loss from a variety of starting points.
\end{enumerate}
The algorithm first tries Methods 1 and 2 on every allowed register size, smallest first, provided the old code is given as an explicit matrix. If they fail, it treats one register size at a time, again smallest first. For each size, it examines the structure of the input code, old errors, and new errors, identifies which of Methods 3-8 are applicable, and tries them one at a time in the order chosen by the router, each in a short trial of typically at most $5$ seconds. Together these trials use at most half of the time allotted to the size (unless the register is too large for the dense minimization), so lower-ranked methods may not run at all; the rest of the time goes to the Knill-Laflamme minimization of Method 11. The first code that passes the acceptance test ends the search. If it uses more physical qubits than the smallest allowed size, the algorithm then performs a second pass which attempts to find another valid QEC with fewer physical qubits. Two of the heuristics (Methods 9 and 10) run inside Method 11 rather than as separate stages: a proposal of theirs that already passes the acceptance test is returned at once, and the others become starting points for Method 11, as do candidates of Methods 3, 6, 7 and 8 that fail the final check.

\begin{figure}[ht]
\centering
\resizebox{\ifdim\width>\linewidth\linewidth\else\width\fi}{!}{%
\begin{tikzpicture}[
  fam/.style={draw=ink!40,fill=pale,rounded corners=4pt,line width=0.6pt},
  ftitle/.style={font=\sffamily\bfseries\small,text=ink,align=center,text width=3.6cm,anchor=north},
  fbet/.style={font=\footnotesize,text=muted,align=center,text width=3.5cm,anchor=north},
  m/.style={circle,fill=accent,text=white,font=\sffamily\bfseries\small,inner sep=0pt,minimum size=7.2mm},
  mp/.style={m,fill=white,draw=accent,text=accent,line width=1pt},
  feed/.style={-{Latex[length=2.4mm]},line width=0.9pt,dashed,draw=warm,rounded corners=3pt},
  link/.style={line width=0.9pt,dashed,draw=warm},
]
\foreach \c/\t/\b in {
  -6.225/{Rearrange the\\old code}/{The old code (or the five-qubit code) works once it is moved, shuffled or turned.},
  -2.075/{Blend two versions\\of the old code}/{Two copies of the old code, tied to a flag qubit, cancel each other's failures.},
  2.075/{Read the code off\\the errors}/{The errors have an exact structure that dictates a code.},
  6.225/{Search a\\smaller space}/{The answer lies in, or starts from, a small well-chosen region.}}{
  \draw[fam] (\c-1.925,-1.45) rectangle (\c+1.925,2.35);
  \node[ftitle] at (\c,2.22) {\t};
  \node[fbet] at (\c,1.25) {\b};
}
\node[m]  (m1)  at (-6.675,-0.85) {1};  \node[m]  (m2)  at (-5.775,-0.85) {2};
\node[m]  (m3)  at (-2.525,-0.85) {3};  \node[mp] (m9)  at (-1.625,-0.85) {9};
\node[m]  (m6)  at (1.625,-0.85)  {6};  \node[m]  (m7)  at (2.525,-0.85)  {7};
\node[m]  (m4)  at (5.325,-0.85)  {4};  \node[m]  (m5)  at (6.225,-0.85)  {5};
\node[mp] (m10) at (7.125,-0.85)  {10};
\draw[fam,fill=palewarm,draw=warm!50] (-8.15,-4.75) rectangle (8.15,-2.75);
\node[font=\sffamily\bfseries\small,text=ink,anchor=west] at (-7.9,-3.3) {Search everything};
\node[font=\footnotesize,text=muted,anchor=west,align=left,text width=6.8cm] at (-7.9,-4.1)
  {Adjust all the codewords numerically until the Knill-Laflamme conditions hold. Applies to any problem that fits in memory.};
\node[m] (m8)  at (0.0,-3.75) {8};
\node[m] (m11) at (1.4,-3.75) {11};
\node[draw=warm,fill=white,rounded corners=2pt,font=\footnotesize\itshape,text=warm,
      inner xsep=4pt,inner ysep=2.5pt,minimum width=3.0cm] (pool) at (1.2,-2.1) {starting points};
\draw[feed] (m3.south) |- (pool.west);
\draw[link] (m9.south) -- (m9.south |- pool.west);
\fill[warm] (m9.south |- pool.west) circle (1.3pt);
\draw[feed] (m6.south) -- (m6.south |- pool.north);
\draw[feed] (m7.south) -- (m7.south |- pool.north);
\draw[feed] (m10.south) |- (pool.east);
\draw[feed] (m8.north) -- (m8.north |- pool.south);
\draw[feed] (m11.north |- pool.south) -- (m11.north);
\node[font=\footnotesize\itshape,text=warm,anchor=west,align=left,text width=4.6cm] at (3.1,-3.75)
  {Method 11 starts from up to three of these, plus perturbed and random codes.};
\node[m,minimum size=4.6mm] at (-7.75,-5.25) {};
\node[font=\footnotesize,text=muted,anchor=west] at (-7.45,-5.25) {runs as a stage of its own};
\node[mp,minimum size=4.6mm] at (-2.9,-5.25) {};
\node[font=\footnotesize,text=muted,anchor=west] at (-2.6,-5.25) {runs inside Method 11, mainly to supply starting points};
\end{tikzpicture}%
}
\caption{The eleven methods grouped by the structure that each one exploits. The four shortcut families sit on top; the general search underneath assumes no structure and is the backstop for any problem that fits in memory. Every method returns a code as soon as one of its candidates passes the acceptance test. Dashed arrows show the methods whose candidates, if they fail the test, become starting points for Method 11; Methods 1, 2, 4 and 5 pass nothing on.}
\label{fig:map}
\end{figure}
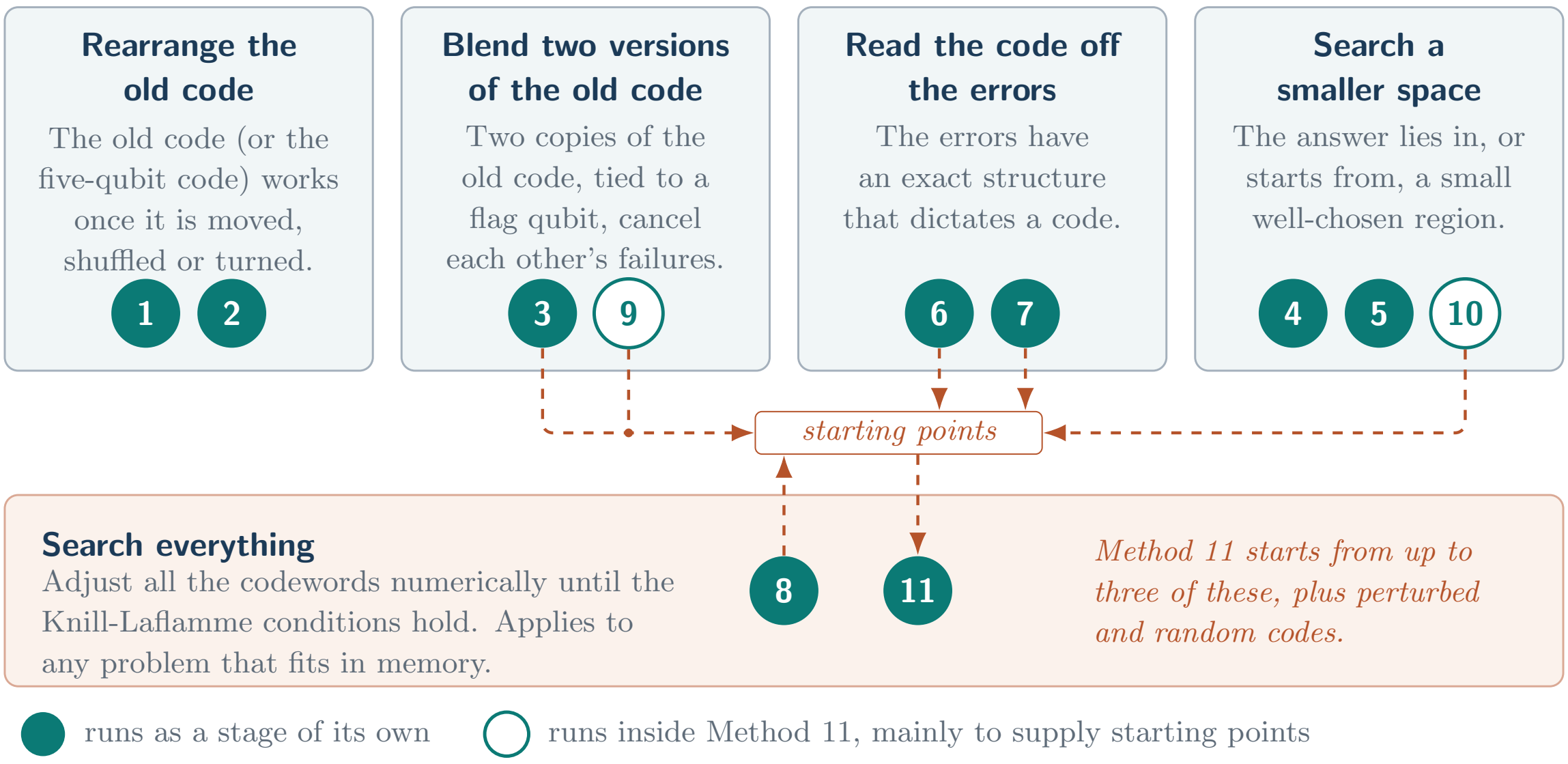

Brief descriptions of the heuristics in each of the categories follow. For completeness, we also include some details on the eleventh fallback method, which falls into the same category as method 8. A schematic diagram of these heuristics is presented in Figure \ref{fig:map}.

Throughout this appendix, $n = n_0 + m$ is the number of qubits in the register being searched and $D = 2^n$. We write $\bar V_0 = V_0 \otimes \ket{0}^{\otimes m}$ for the old code with the added qubits in $\ket{0}$, $\ket{y_\pm} = (\ket{0} \pm i\ket{1})/\sqrt{2}$ for the eigenstates of $Y$, and $\operatorname{tl}(X) = X - \frac{1}{K}\text{tr}(X)\, I_K$ for the traceless part of a $K\times K$ matrix, so that the Knill-Laflamme conditions~\eqref{eq:KN} read $\operatorname{tl}(V^\dagger E_a^\dagger E_b V) = 0$ for every ordered pair of errors in $\mE_m$. Every error is rescaled to unit spectral norm. Whichever method produces it, a candidate is returned only if it passes the acceptance test of Section \ref{sec:success} on the complete list $\mE_m$.

The old code can be supplied in three formats: as an explicit $2^{n_0} \times K$ matrix; as a Clifford encoding circuit, a list of Hadamard, phase, CNOT and SWAP gates that maps $k$ logical inputs and $n_0 - k$ helper qubits in $\ket{0}$ to the code; or in the sector form used by Method 4, a list of bit strings together with a small matrix. Errors can likewise be given as dense, diagonal or sparse matrices or as sums of Pauli strings. Every format describes the same isometry $V_0$, but the format decides which methods can run. Methods 1-3 need the matrix, and Method 5 needs the circuit, which the program never reconstructs from a matrix. Method 4 can start from any format, since it uses only the number of codewords, and Methods 6-11 first expand a compact code into a matrix, if it fits in memory. The compact formats are what make large registers tractable: as a matrix, a 28-qubit code with $K = 2$ would occupy about 8\,GB.

\subsection{Rearrange the old code}\label{app:rearrange}

\subsubsection*{\ul{\it Method 1: try rewired and re-oriented copies}}

The most conservative guess is that the old code already works once its qubits are relabelled and the axes of each qubit are re-oriented. Method 1 therefore tries codes of the form
\begin{equation}\label{eq:app-m1}
    V = (C_1 \otimes \cdots \otimes C_n)\, P_\pi\, \bar V_0 \, ,
\end{equation}
where $P_\pi$ permutes the $n$ qubits and each $C_q$ is one of the 24 single-qubit Clifford gates (up to a phase). This is equivalent to testing $\bar V_0$ against the transformed errors $W^\dagger E W$ with $W = (\otimes_q C_q) P_\pi$. A good $W$ makes each new error act trivially on the code, act like one of the old errors, or map the code to an orthogonal subspace. For example, the three-qubit repetition code with old errors $\{I, X_1, X_2, X_3\}$ fails against $Y_1Y_2$ and $Y_2Y_3$, but its copy in the $Y$ basis, $\{\ket{y_+y_+y_+}, \ket{y_-y_-y_-}\}$, is unchanged by both $YY$ errors and still corrects single bit flips.

The candidates are, in order: $\bar V_0$ itself, which detects when the old code already suffices; all transpositions of two qubits; a Hadamard or phase gate on one qubit; and up to 512 random draws of $(\pi, C_1, \ldots, C_n)$. For $K = 2$ and $n \geq 5$, the same moves are also applied to the five-qubit perfect code. The first candidate that passes the full test is returned. Added qubits are never entangled with the code. Method 1 runs for at most two seconds (or $20\%$ of the time budget, if smaller), and only when the old code is an explicit matrix with $2 \leq K \leq 8$, $n \leq 9$ and at most 64 errors, and it skips register sizes at which every error is diagonal, which are left to Method 4.

\subsubsection*{\ul{\it Method 2: move the code away from multi-qubit faults}}

A correlated fault such as $X_1X_2$ can defeat a code simply because it affects two of its qubits. Method 2 keeps the old code intact but moves some of its qubits onto added positions, $V = P_\sigma \bar V_0$, leaving the vacated positions as spare qubits in $\ket{0}$. It ranks layouts by how many code qubits each new error $F \in \mF_m$ still affects beyond the first,
\begin{equation}\label{eq:app-m2}
    \text{pen}_\sigma(F) = \max\Big(0,\; \big|\text{supp}(F) \cap \sigma(\{1, \ldots, n_0\})\big| - 1\Big) \, ,
\end{equation}
using the largest penalty, then the total penalty, then the number of moved qubits. For example, moving the first qubit of the repetition code to an added fourth position gives the code $\{\ket{0000}, \ket{0111}\}$, on which $X_1X_2$ flips one code qubit and the spare instead of two code qubits.

Up to twelve of the best layouts are passed to the full test, within about 0.4\,s per register size. Method 2 runs only if Method 1 has not succeeded, on registers of up to 14 qubits. Its candidates belong to Method 1's family but are chosen by looking at which qubits the new faults affect. Method 1 usually finds such codes first on small registers, so Method 2 matters mainly for registers of 10 to 14 qubits. A moved qubit is protected only against the errors listed for its new position.

\subsection{Blend two versions of the old code}\label{app:blend}

Methods 3 and 9 add a flag qubit $f$ and split every codeword into two halves, the old code and a modified copy of it, but they differ in their approach to finding a valid code using this split ansatz.

\subsubsection*{\ul{\it Method 3: seek two copies whose errors cancel}}

Method 3 uses
\begin{equation}\label{eq:app-m3}
    V = \tfrac{1}{\sqrt{2}} \big( V_0 \otimes \ket{0}_f + P V_0 R \otimes \ket{1}_f \big) \, ,
\end{equation}
where $P$ is a Pauli string on the old qubits and $R$ is a $K \times K$ unitary that relabels the logical states of the copy. For errors that do not act on the flag, the Knill-Laflamme matrix of $V$ is the average of those of the two halves, $\frac12 (A_{ab} + R^\dagger B_{ab} R)$, where $A_{ab} = V_0^\dagger E_a^\dagger E_b V_0$ and $B_{ab}$ is the same matrix for $PV_0$. A collision in the old code, $\operatorname{tl}(A_{ab}) \neq 0$, is cancelled if $R^\dagger \operatorname{tl}(B_{ab}) R = -\operatorname{tl}(A_{ab})$, that is, if $\operatorname{tl}(B_{ab}) R + R \operatorname{tl}(A_{ab}) = 0$, which is linear in $R$. For example, the collision $X_1\ket{000} = X_2X_3\ket{111}$ in the repetition code is cancelled by $P = X_2$ and $R = \text{diag}(1,-1)$.

Noise on the flag restricts the copy. A phase flip $Z_f$ turns the average into a difference, so each half must satisfy the conditions for single errors on its own, and a bit flip $X_f$ or $Y_f$ swaps the halves, so no error may connect the copy to the old code. Method 3 therefore requires exactly one added qubit with its $X$, $Y$ and $Z$ errors listed, and new errors that act on the old qubits or on the flag but not on both. It scans Pauli strings $P$ in order of increasing weight, keeps up to eight admissible ones, solves the linear system for each by a singular value decomposition, and takes the unitary polar factor of the solution. At most two candidates are built, and failures become starting points for Method 11.

\subsubsection*{\ul{\it Method 9: try a collection of two half-codes}}

Method 9 uses the same two-half form but attempts to guess a valid code rather than solving directly. The flag is the last added qubit (other added qubits are set to $\ket{0}$), and the copy is the old code moved by one of its own errors,
\begin{equation}\label{eq:app-m9}
    V = \tfrac{1}{\sqrt{2}} \big( V_0 \otimes \ket{0}_f + \phi\, E_k V_0 R \otimes \ket{1}_f \big) \, .
\end{equation}
Here $E_k$ is one of the first eight old errors for which $E_k V_0$ is again an isometry up to scale, $R$ is one of at most 32 logical relabellings (the identity, a sign flip of one logical state, and the clock and shift operators $X^a Z^b$ on $\mbC^K$), and $\phi \in \{1, i\}$, which gives twelve candidates per copy when $K = 2$. For example, $\{\ket{00}, \ket{11}\}$ with old errors $\{I, X_1\}$ fails against the new error $X_2$, since $X_1\ket{11} = X_2\ket{00}$. With an added qubit subject to $X_3$, the entry $E_k = I$, $R = \text{diag}(-1, 1)$, $\phi = i$ gives $\{\ket{00}\ket{y_-}, \ket{11}\ket{y_+}\}$, which stores a second copy of the logical bit in the flag.

Candidates are scored with the loss $L(V)$ of Section~\ref{sec:algorithm}. One at the acceptance level is checked and returned at once, the scan stops after four consecutive candidates without a $0.1\%$ improvement (once at least eight have been scored), and the best candidates become starting points for Method 11. Method 9 runs only inside Method 11, for $K \leq 8$. Unlike Method 3, it accepts a noiseless or a noisy flag, since $L(V)$ includes whatever flag errors are listed, and its copies sit where an old error moves the code rather than where no error reaches.

\subsection{Read the code off the errors}\label{app:read_off}

Methods 6 and 7 ignore the old code and attempt to directly produce a new code \emph{de novo} based on the structure of the errors.

\subsubsection*{\ul{\it Method 6: balance the averages}}

Method 6 applies when all products $E_a^\dagger E_b$ are diagonal in one orthonormal basis $\{\ket{e_x}\}$, with eigenvalues $\lambda^{ab}_x$, as for dephasing, for bit flips alone, or for powers of one unitary. Each codeword is built from its own set $S_j$ of basis states,
\begin{equation}\label{eq:app-m6}
    \ket{j_L} = \sum_{x \in S_j} \sqrt{p_x}\, \ket{e_x}, \qquad \sum_{x \in S_j} p_x \lambda^{ab}_x = c_{ab} \quad \text{for all } j, a, b \, ,
\end{equation}
with weights $p_x \geq 0$ that sum to one on each set. Disjoint sets make the off-diagonal Knill-Laflamme entries vanish, and~\eqref{eq:app-m6} gives every codeword the same average of every product. For the phase flips $\{I, Z_1, Z_2, Z_3\}$, for example, the even- and odd-parity bit strings with equal weights give the three-qubit phase-flip code.

The basis is found by diagonalizing a random Hermitian combination of the products. If some product is not diagonal in it, which in practice means that some errors do not commute, the method does not apply. The basis is then split into $K$ sets of approximately equal size, with up to 24 splits tried, and a linear program finds the weights. At most two candidates are built, and failures become starting points for Method 11. The method is limited to $n \leq 7$ and can miss the split that works.

\subsubsection*{\ul{\it Method 7: exploit a noiseless subsystem}}

Method 7 looks for a symmetry instead. The errors and their adjoints generate an algebra that decomposes the Hilbert space as $\mH \cong \bigoplus_\lambda \mbC^{n_\lambda} \otimes \mbC^{d_\lambda}$, with every error acting as $E_a \cong \bigoplus_\lambda E_a^{(\lambda)} \otimes I_{d_\lambda}$. If some multiplicity satisfies $d_\lambda \geq K$, fixing a state $\ket{\psi} \in \mbC^{n_\lambda}$ gives
\begin{equation}\label{eq:app-m7}
    \ket{j_L} = \ket{\psi} \otimes \ket{j} \in \mbC^{n_\lambda} \otimes \mbC^{d_\lambda}, \qquad \bra{i_L} E_a^\dagger E_b \ket{j_L} = \bra{\psi} E_a^{(\lambda)\dagger} E_b^{(\lambda)} \ket{\psi}\, \delta_{ij} \, ,
\end{equation}
so the Knill-Laflamme conditions hold by construction. This is a noiseless subsystem, with the noisy factor fixed so that the result is an ordinary code. For collective errors such as $S_x = \sum_i X_i$ and $S_z = \sum_i Z_i$ on three qubits, for example, the two copies of spin $\frac12$ give the codewords $\ket{0_L}, \ket{1_L} = \frac{1}{\sqrt{3}} \big( \ket{001} + \omega^{\pm 1} \ket{010} + \omega^{\mp 1} \ket{100} \big)$ with $\omega = e^{2\pi i/3}$, whose logical information is the direction in which the phase circulates.

The program computes the commutant of the errors and their adjoints as the null space of a $D^2 \times D^2$ linear system, which limits it to $n \leq 5$. A random Hermitian element of the commutant splits the space into blocks that no error connects, and a second random element identifies equivalent blocks and aligns their bases. Up to two candidates are built, and failures become starting points for Method 11. Because it protects against arbitrary products of the errors, not just pairs, the construction misses most ordinary codes and fails if any error breaks the symmetry. It complements Method 6: independent bit flips commute but leave no protected subsystem, while collective noise has one but does not commute.

\subsection{Search a smaller space}\label{app:smaller}

Methods 4 and 5 confine the code to a small family that can be stored compactly, which lets them treat registers too large for Methods 8 and 11.

\subsubsection*{\ul{\it Method 4: search inside a group of bit strings}}

Method 4 uses an error that is diagonal in the computational basis, such as a phase flip, a controlled phase or a projector. On a level set $S$ of bit strings where it takes a single value, the error acts as a scalar, so any code supported on $S$ is immune to it and to every other diagonal error that is constant on $S$. Method 4 searches over
\begin{equation}\label{eq:app-m4}
    V = J T, \qquad V^\dagger E_a^\dagger E_b V = T^\dagger (E_a J)^\dagger (E_b J)\, T \, ,
\end{equation}
where $J$ embeds the span of $\{\ket{x}\}_{x \in S}$ and $T$ is an $|S| \times K$ isometry. The actions $E_a J$ are kept in full, including the parts that leave $S$. Projecting each error onto the sector first, as $J^\dagger E_a J$, would discard this leakage and can both reject valid codes and accept invalid ones.

Candidate sectors are the level sets with $K \leq |S| < D$ of all exactly diagonal errors, new errors first, ranked by how many diagonal errors are constant on them and then by size. The top four are searched in turn with the optimizer of Method 11, from one random start each. Method 4 runs when $n > 9$, when the old code is supplied in sector form, or when an error is explicitly diagonal or sparse, unless Method 5 applies. It misses codes that are not supported in a single sector, such as most codes built from $\ket{\pm}$ states.

\subsubsection*{\ul{\it Method 5: edit a few inputs of the old encoding circuit}}

Method 5 applies when the old code is supplied in circuit form, as a Clifford encoding circuit $U$ acting on $k$ logical inputs and $n_0 - k$ helper inputs in $\ket{0}$, and every error is a sum of Pauli strings. Errors are pulled back to the inputs, $\tilde E = U^\dagger E U$, where they remain sums of Pauli strings and are stored as bit strings rather than $D \times D$ matrices. A new error is harmful when its pull-back is a logical operator times $Z$ on helpers, which the state $\ket{0}$ cannot detect. Method 5 keeps $U$ and changes the input state only on a small set $A$ of wires, the patch, which always contains the added qubits:
\begin{equation}\label{eq:app-m5}
    V = (U \otimes I_{2^m}) \big( T_A \otimes I_{\bar L} \otimes \ket{0}_{\bar H} \big) \, ,
\end{equation}
up to an ordering of the wires. Here $T_A$ is an isometry from the logical inputs in $A$ to all wires of $A$, the other logical inputs $\bar L$ pass through unchanged, and the other helpers $\bar H$ stay in $\ket{0}$.

The conditions then involve $T_A$ alone: every Pauli term of $\tilde E_a^\dagger \tilde E_b$ that acts nontrivially on $\bar L$ must be mapped by $T_A$ to an orthogonal state, and the remaining terms must act on the patch as scalars. The patch, at most seven wires of which at most three are logical inputs (so $T_A$ has at most 128 rows), is chosen among the inputs touched by the harmful pull-backs, and $T_A$ is optimized with the engine of Method 11 from two starts. For the CNOT encoder of the repetition code, for example, a new $Z_2$ pulls back to the silent logical error $Z_1Z_2$, and a Bell pair on helper 2 and an added qubit makes it detectable. Method 5 thus reaches registers of tens of qubits when the pull-backs touch few inputs, but it needs the circuit and never changes it.

\subsubsection*{\ul{\it Method 10: use an eigenspace where one error simplifies}}

In practice, method 10 mainly proposes starting points for Method 11, although it can return valid codes on its own. If an error $E$ is normal and has an eigenspace of dimension $d_\lambda \geq K$ with orthonormal basis $Q_\lambda$, any code in that eigenspace sees $E$ as a scalar,
\begin{equation}\label{eq:app-m10}
    V = Q_\lambda W \quad \Longrightarrow \quad V^\dagger E_a^\dagger E\, V = \lambda\, V^\dagger E_a^\dagger V \quad \text{for all } a \, ,
\end{equation}
so every condition involving $E$ reduces to one on a single error. Method 10 takes the first four errors on the list, new errors first, skips those that are not normal (such as $\ket{0}\bra{1}$), and draws a Haar-random isometry $W$ in each eigenspace with $K \leq d_\lambda < D$, smallest first, up to four proposals in all.

The idea resembles that of Method 4, but an eigenspace may consist of superpositions of bit strings, and it is a starting line rather than a fence: Method 11 refines the proposal over all isometries. For example, if a two-qubit code with errors $\{I, Z_1\}$ must also tolerate an unwanted SWAP of its two qubits, every valid code lies in the symmetric eigenspace of SWAP, which no set of bit strings spans. Proposals are screened like those of Method 9: one that already passes the acceptance test is returned as it is, and the rest compete for Method 11's three structured starts. Method 10 runs only inside Method 11, for $n \leq 9$. Since an eigenspace start is not reliably better than a perturbed or random one, its value lies mainly in diversity.

\subsection{Search everything}\label{app:everything}

Methods 8 and 11 use the same kind of optimizer described under Method 11 and differ in the loss.

\subsubsection*{\ul{\it Method 8: simplify the equations, then search}}

The $M^2$ terms of $L(V)$ are redundant, since the conditions depend only on the span of the products $E_a^\dagger E_b$, and they weight the independent conditions very unevenly. Method 8 instead uses a singular value decomposition (with relative cutoff $10^{-12}$) to find an orthogonal basis $\{Q_r\}_{r=1}^{R}$, scaled to a common Frobenius norm, of traceless Hermitian matrices that span the Hermitian and anti-Hermitian parts of all the products, and minimizes
\begin{equation}\label{eq:app-m8}
    L_8(V) = \frac{1}{K} \sum_{r=1}^{R} \big\| \operatorname{tl}(V^\dagger Q_r V) \big\|_F^2 \, .
\end{equation}
This loss vanishes exactly when $L(V)$ does, but every independent requirement carries unit weight. In $L(V)$, requirements that occur rarely or weakly among the products can carry weights orders of magnitude smaller, which an optimizer easily neglects.

Method 8 first runs a quick screen (at most 0.15\,s) of two-half codes like those of Method 9 when qubits are added, $1 < K \leq 4$ and $D \leq 256$. It then searches from two perturbations of $\bar V_0$ (or from the screen's best guess), and a result that improves on the old code but fails the test becomes a starting point for Method 11. Storing every error and every $Q_r$ as a full matrix limits Method 8 to small registers, and it treats small error components that the acceptance test would forgive as full-strength requirements.

\subsubsection*{\ul{\it Method 11: search everything, from several starts}}

Method 11 minimizes the loss $L(V)$ of Section \ref{sec:algorithm}, which runs over the same ordered pairs of normalized errors as the acceptance test but averages their squared violations instead of taking the worst one. The code is the orthonormal QR factor of an unconstrained $D \times K$ matrix. The optimizer takes L-BFGS steps and, when the loss is small or progress stalls and memory allows, damped Gauss-Newton (Levenberg-Marquardt) steps on the Grassmannian, which converge quickly near a solution. Only the images $E_a V$ are stored, so Method 11 reaches larger registers than Method 8. Each register size gets up to six starts: perturbations of $\bar V_0$ with relative Frobenius norm $0.02$, $0.2$ and $0.65$, projected back to isometries; Haar-random isometries; and up to three proposals from Methods 9 and 10 or near misses of Methods 3 and 6-8. At least one perturbed and one random start are always included. Starts and optimizer steps come from overall budgets (by default 6 starts and 1000 steps) that are shared with Methods 4, 5 and 8 and split evenly among the register sizes still to be tried, so a size can receive fewer than six starts.

At most three searches are live at once. A scheduler gives out bursts of typically eight steps and pauses each search with its optimizer state intact. After equal pilot bursts, and with at least half of all bursts reserved for the perturbed and random starts, the next burst goes to the search $i$ with the largest score. The score is computed using the decrease in the log-loss per second, which rewards recent progress; it adds a bonus for searches that have had relatively few bursts, which encourages exploration; and it penalizes searches based on the number of consecutive bursts without progress. This scoring system leads to a balance between exploration and exploitation, as is desirable in solutions to multi-armed bandit problems. Searches with the weakest pilots are retired to admit waiting starts, and the full test runs whenever a loss reaches the acceptance level. Method 11 receives at least half of each register size's time, and its failure does not show that no code exists.

\section{Benchmark problems and reproducibility}\label{app:benchmark}

This Appendix collects some ancillary information about the families of errors which were used for the benchmarking whose results are presented in Table \ref{tab:comparison}. Instructions for reproducing these results can be found at \url{https://github.com/cferko/DMGQN}.

A brief comment about problem selection is in order. As we have described, the input to our code adaptation algorithm is a tuple of the form (old code, old errors, new errors). There is no natural measure on the space of all such tuples, and thus there is no straightforward sense in which we can draw ``representative'' random problems for our algorithm or other algorithms against which we wish to compare it.\footnote{The only exception would be errors arising from Haar-random multi-local unitaries, which of course are associated with the Haar measure. However, in order to correct several Haar-random errors, it generically becomes necessary to correct arbitrary errors on multiple qubits. This defeats the purpose of restricting to specific bespoke errors, which is the motivation for the present work.} Rather than attempting to find such a natural measure, we have instead elected to choose a diverse collection of examples in order to investigate the performance of our algorithm in different cases. Some of these families of problems (such as crosstalk, amplitude damping, dephasing, and so on) are hardware-inspired, i.e. they are motivated by specific errors that can occur in physical quantum computers. Others, such as Haar-random errors, are less physically realistic but are included in order to investigate the robustness of our algorithm at finding codes that can correct more generic classes of errors.

Because our approach employs several heuristics, its performance is sensitively dependent upon the problems used for evaluation. If one selects classes of problems which are susceptible to the heuristic methods in our codebase, then it will of course perform better; conversely, if one intentionally chooses problems against which these heuristics are ineffective, then our algorithm must fall back on direct Knill-Laflamme loss minimization and will exhibit inferior results. Thus it is often possible to predict whether DMGQN will outperform other algorithms on a given family of problems by asking whether that family exhibits one of the additional structures targeted by our heuristics.

Brief descriptions of each family of problems in Table \ref{tab:comparison} can be found below.

\subsubsection*{\ul{\it Family 1: Hook errors}}

In a stabilizer code, one detects errors by measuring the eigenvalues of the stabilizer generators, a procedure known as syndrome extraction. Since these generators generally act on several physical qubits, their measurement can be implemented by introducing an auxiliary qubit (an ancilla) which interacts successively with each of the data qubits in the support of the stabilizer. An error on the ancilla during this procedure can therefore propagate to multiple data qubits, giving rise to a correlated error known as a ``hook'' error. For example, consider measuring an $X$-type stabilizer with an ancilla $a$ as the control of a sequence of CNOT gates. If the last two targets are $i$ and $j$, an $X_a$ fault just before these two gates propagates to $X_a X_i X_j$, leaving the weight-two hook error $X_i X_j$ on the data. Similarly, for a $Z$-type check with the ancilla as the target, a $Z_a$ fault can induce $Z_i Z_j$. The order of the CNOT gates determines which pair is affected. If $X_i X_j X_\ell$ is a nontrivial logical operator, the hook $X_i X_j$ has the same syndrome as the single-qubit error $X_\ell$, and the code cannot correct both.

Six problems start from the distance-$3$ rotated surface code on $n_0 = 9$ data qubits with $K = 2$. Of the eight choices of CNOT order we considered for the $X$ and $Z$ checks, we retain the six for which the old code fails to correct the hooks together with the single-qubit errors. The other four problems use the hooks of the Steane $[[7,1,3]]$ code and the $[[8,3,3]]$, $[[9,3,3]]$, and $[[10,4,3]]$ codes. We allow up to two additional qubits for the surface code and one for each of the other codes.

\subsubsection*{\ul{\it Family 2: ZZ crosstalk}}

This family is motivated by unwanted interactions between neighboring qubits in superconducting quantum computers. In particular, even when no two-qubit gate is being applied, a residual coupling of the form $H_{ij} = J_{ij} Z_i Z_j$ can persist between neighboring qubits, a phenomenon known as $ZZ$ crosstalk. Such an interaction acting for a time $t$ induces a unitary error of the form
\begin{align}
    e^{- i \theta Z_i Z_j } = \cos ( \theta ) \, I - i \sin ( \theta ) \, Z_i Z_j \, ,
\end{align}
where $\theta = J_{ij} t$. Since the old error set contains the identity, adding $Z_i Z_j$ suffices to correct this rotation for any angle $\theta$. We arrange the qubits on a line or a ring and add a separate error $Z_i Z_j$ for each neighboring pair. This choice of single-qubit and nearest-neighbor errors is also the one used in VarQEC \cite{Cao_2022_VarQEC}.

Five problems in this class start from the $[[8,3,3]]$, $[[9,3,3]]$, $[[10,4,3]]$, $[[11,5,3]]$, and $[[12,6,3]]$ codes. For each of these codes we also consider a subspace of half its dimension, encoding one fewer logical qubit. The Knill-Laflamme conditions (\ref{eq:KN}) continue to hold upon restriction to a subspace, so all ten old codes correct every single-qubit Pauli error. In each problem we ask whether we can retain this protection and correct the neighboring $ZZ$ errors at fixed $K$, allowing at most one additional physical qubit.

\subsubsection*{\ul{\it Family 3: Correlated two-qubit faults}}

A faulty two-qubit gate can induce a Pauli error on both qubits at once. We choose $r \in \{ 1, 2, 3 \}$ disjoint pairs of qubits at random and add one Pauli error $\sigma_i \sigma_j'$ on each chosen pair $(i, j)$, with $\sigma , \sigma' \in \{ X, Y, Z \}$. We redraw the Pauli operators until the old code fails to correct the enlarged error set. The old codes range from the five-qubit code to the $[[ 10, 4, 3 ]]$ code and include the Steane and $[[ 8, 3, 3 ]]$ codes.

We allow up to one noiseless qubit per faulty pair. For example, suppose that the new error is $X_i Z_j$. Following Method 2 (Appendix \ref{app:rearrange}), we can move the code qubit at site $i$ to a noiseless site, leaving a spare qubit in the state $\ket{0}$ at $i$. The fault then flips the spare qubit and acts on the code only through $Z_j$, an error that the old code already corrects. Since the pairs are disjoint, moving one qubit from each pair in this way leaves every fault acting on at most one code qubit. The search also tests whether fewer than $r$ added qubits suffice.

\subsubsection*{\ul{\it Family 4: Coherent two-qubit gate errors}}

A small error in the calibration of a two-qubit gate can cause a systematic overrotation each time the gate is applied. In this family, we choose one to three pairs of neighboring qubits and assign a fixed unitary error $U_{ij}$ to each pair $(i, j)$. Examples include an unwanted cross-resonance rotation, an exchange interaction, and a miscalibrated sequence of two pulses. In five of the problems, the parameters specifying the unwanted unitary rotations are drawn randomly and held fixed throughout the search for a new code. One problem uses a Haar-random two-qubit unitary. We start from repetition, phase-flip, Steane, and Shor codes with $5 \leq n_0 \leq 12$, and we allow one additional qubit with its own single-qubit errors.

Each $U_{ij}$ enters $\mF_m$ as a single operator. For example, if we expand $U_{ij} = \sum_P c_P P$ in the two-qubit Pauli basis, the Knill-Laflamme condition $(\ref{eq:KN})$ for an old error $E$ and the new error $U_{ij}$ reads
\begin{align}
    V^\dagger E^\dagger U_{ij} V = \sum_P c_P V^\dagger E^\dagger P V = \alpha_{E, U_{ij}} I_K \, . 
\end{align}
The traceless parts of the terms in this sum can cancel. In the SAT comparison, we ask the code to correct each Pauli string with $c_P \neq 0$, so each of these traceless parts must vanish separately. This stronger requirement can exclude codes which correct the specified gate error.

\subsubsection*{\ul{\it Family 5: Amplitude damping}}

Amplitude damping is an error which induces the relaxation of $\ket{1}$ to $\ket{0}$. On one qubit, with damping probability $\gamma$, it has the Kraus operators
\begin{align}\label{eq:app_damping}
    A_0 = \ket{0} \bra{0} + \sqrt{1 - \gamma} \, \ket{1} \bra{1} \, , \qquad A_1 = \sqrt{\gamma} \, \ket{0} \bra{1} \, .
\end{align}
Both the ``jump'' $A_1$, which removes an excitation, and the no-jump operator $A_0$, which still shrinks the amplitude of $\ket{1}$, enter the new error list $\mF_m$. In example problems within this family, damping acts on either a single qubit, jointly on two qubits, or collectively on a pair -- at one or two sites -- with probability $0.15 \leq \gamma \leq 0.4$. The old codes in these problems have between $n_0 = 3$ and $n_0 = 10$ qubits and include repetition, phase-flip, Steane, and Shor codes. Damping of one qubit lies in the span of its single-qubit Pauli errors, which the Steane and Shor codes already correct, so their problems involve damping of pairs of qubits instead. One added qubit, with its own $X$, $Y$, and $Z$ errors, is allowed.

Energy relaxation is the main non-unitary error on most qubit platforms, including superconducting qubits \cite{Krantz_2019_guide}. Neither operator in (\ref{eq:app_damping}) is a Pauli or a unitary, and although $A_0$ is close to the identity, correcting damping exactly is demanding: the products $A_a^\dagger A_b$ span every operator on the damped qubit, so the code must detect every single-qubit error there. In a bit-flip repetition code, for instance, a jump can only come from $\ket{1 \ldots 1}$, so its occurrence alone reveals the logical state, whereas a code that keeps a damped qubit in $\ket{0}$ -- which $A_1$ annihilates and $A_0$ leaves unchanged -- escapes that damping. Damping is a classic case for tailored codes: the four-qubit code of \cite{Leung_1997} saves a qubit over the five-qubit code, and VarQEC treats collective damping of neighboring pairs \cite{Cao_2022_VarQEC}. Both aim at approximate correction, whereas the test of Section \ref{sec:success} requires (\ref{eq:KN}) exactly for both Kraus operators at the given $\gamma$, which the four-qubit code fails.

\subsubsection*{\ul{\it Family 6: Pauli-combination errors}}

This class introduces new errors which are sums of Pauli strings, each entered as a single operator. Four problems add a collective error, which acts identically on every qubit: the dephasing error $\sum_q Z_q$ with the five- and seven-qubit repetition codes as old codes, $\sum_q X_q$ on the five-qubit phase-flip code, and the lowering error $J_- = \sum_q \sigma^-_q$ (with $\sigma^- = \ket{0} \bra{1}$) together with $J_-^2$ on the five-qubit repetition code. Four problems add the exchange term $\frac{1}{2} \left( X_i X_j + Y_i Y_j \right)$, which swaps $\ket{01}$ and $\ket{10}$, on neighboring pairs starting from the Steane, five-qubit, $[[8,3,3]]$, and $[[9,3,3]]$ codes. The last two add the projector $\ket{11} \bra{11}$ on neighboring pairs of the Steane and Shor codes, which is the non-trivial part of a conditional phase error $e^{-i\phi \ket{11}\bra{11}}$. The old errors are single-qubit $X$ errors for the repetition code, $Z$ errors for the phase-flip code, and all single-qubit Pauli errors for the others.

These operators describe correlated noise, e.g. dephasing induced by a field that all qubits share \cite{Zanardi_1997_noiseless,Kielpinski_2001_DFS}, decay into a common mode, and the exchange and conditional phase interactions behind common two-qubit gates \cite{Krantz_2019_guide}. Because the Knill-Laflamme condition (\ref{eq:KN}) is linear in each error, a code can correct a sum without correcting its terms one-by-one. For example,
\begin{align}\label{app:KN_linear_example}
    \left( X_1 X_2 + Y_1 Y_2 \right) \ket{00} = \left( X_1 X_2 + Y_1 Y_2 \right) \ket{11} = 0 \, ,
\end{align}
so the exchange term is harmless on the code $\{ \ket{00} , \ket{11} \}$, although its term $X_1 X_2$ nonetheless swaps the two codewords. We note that pure collective noise would leave a noiseless subsystem which Method 7 (Appendix \ref{app:read_off}) could exploit, but in these problems the old single-qubit errors break that symmetry.

\subsubsection*{\ul{\it Family 7: Device noise models}}

These problems are modeled on the sparse Pauli-Lindblad form of \cite{vandenBerg_2023}, restricted to two-qubit terms. Each example places a code on a small device layout: the Steane code on a seven-qubit layout with seven coupled pairs, or the distance-$3$ rotated surface code on a $3 \times 3$ grid with twelve coupled pairs, both with $K = 2$. A synthetic noise model gives a rate $\lambda_k$ to each of the nine possible two-qubit Pauli errors $\sigma_i \sigma'_j$ -- with $\sigma$, $\sigma' \in \{ X, Y, Z \}$ -- on every coupled pair $(i, j)$. This gives $9 \cdot 7 = 63$ terms in the seven-qubit layout and $9 \cdot 12 = 108$ terms in the nine-qubit layout. The rates are log-normal,
\begin{align}\label{app:lognormal}
    \log ( \lambda_k ) \sim \mathcal{N} \left( \log \left( 10^{-3} \right) , 1 \right) \, ,
\end{align}
where $\mathcal{N}$ denotes a normal distribution, so a typical rate lies within a factor of $e$ of $10^{-3}$. 

Each problem adds the $\ell$ most likely terms as new errors, for $\ell = 2, 4, 6, 8, 10$ on each layout. Every such error is a Pauli string on at most two qubits, starting from a small ``old'' code, which is often amenable to the rewiring and re-orienting strategy of Method 1 (Appendix \ref{app:rearrange}). In the Steane code, for instance, $X_1 X_2$ completes a weight-three logical operator with a single-qubit error, but the copy with a Hadamard gate on qubit $2$ corrects it, since the Steane code itself corrects $X_1 Z_2$ and the gate only permutes the single-qubit errors. Since the rates $\lambda_k$ in these problems are drawn randomly, the family tests the general error-correction pipeline but does not directly apply to a specific device; in principle, one could generate similar problems with measured values of the rates $\lambda_k$ for specific hardware and run the same algorithm.

\subsubsection*{\ul{\it Family 8: Global dephasing}}

This family models a fluctuating field, such as a stray magnetic field, that every qubit feels in the same way. The field rotates all qubits about the $z$ axis by a common angle, and it is a standard source of decoherence for trapped-ion qubits \cite{Kielpinski_2001_DFS,Monz_2011_14qubit}. We sample the angle at $n$ values, which gives the new errors
\begin{align}\label{app:global_dephasing}
    E_j = e^{-i \theta_j J_z},
    \qquad J_z = \frac{1}{2} \sum_{q=1}^{n} Z_q,
    \qquad \theta_j = j \theta,
    \quad j = 1 , \ldots , n \, ,
\end{align}
where $n$ is the number of qubits in the register, including up to three qubits that may be added. 
The step $\theta$ is a parameter, chosen so that no $\theta_j$ is a multiple of $\pi$. 
With the identity, these errors span every function of $J_z$, so a code that corrects them corrects the field at any angle. The ten problems start from repetition codes on three to six qubits, the five-qubit and Steane codes, and two-dimensional subspaces of the $[[8,3,3]]$, $[[9,3,3]]$, $[[10,4,3]]$ and $[[11,5,3]]$ codes. As usual, a successful code must continue to correct the old errors, which are single-qubit $X$ errors for the repetition codes and all single-qubit Paulis for the others, now on the added qubits as well.

The field alone is easy to protect against. If every state of the code is a superposition of basis states with the same number of ones, the field only multiplies the code by an overall phase, which is the idea behind decoherence-free subspaces \cite{Zanardi_1997_noiseless,Lidar_1998_DFS}. The difficulty is that the code must correct the old errors at the same time. We take $K = 2$ so that a code is known to exist for the larger problems. Indeed, adding a qubit in the state $\ket{0}$ does not change (\ref{eq:KN}) for these errors, so the six-qubit code that DEMOGORQEN finds from the five-qubit code also solves every larger problem.

Stabilizer codes can correct these errors.
The two-qubit code $\{ \ket{01} , \ket{10} \}$, for example, has $J_z = 0$, so no $E_j$ affects it. Stabilizer codes of this kind are known in general \cite{Hu_2022_coherent,Chang_2025_dualHamming}, and concatenating them with a code for single-qubit errors \cite{Lidar_1999_concat} gives codes that correct the old errors too.

\subsubsection*{\ul{\it Family 9: Random Pauli and Haar errors}}

These problems add errors with no particular physical structure. Five examples in this class add between three and six Pauli strings of weight one to four, with random axes and supports, to an existing code on $n_0 = 3$ to $n_0 = 9$ qubits. The other five problems add Haar-random unitaries, one on each of one to three blocks of two or three neighboring qubits, to an existing code on $n_0 = 3$ to $n_0 = 8$ qubits. A random draw can, by chance, act trivially on the code or already be correctable by the old code, so each draw is repeated until the existing code fails on it.

This family acts as a control for our benchmark. Apart from the redraw rule, the errors ignore the code and are independent of one another, so they rarely share a common eigenbasis or enjoy the additional symmetry structure that Methods 6 and 7 use. Furthermore, a Haar-random unitary on $w$ qubits is a dense combination of all $4^w$ Pauli strings on its block. This class of problems therefore primarily tests the general searches of Methods 8 and 11 (as described in Appendix \ref{app:everything}), and checks that the advantage observed in the other families does not come from structure alone. The Haar problems come closest to the ``representative'' random problems discussed at the beginning of this Appendix, but each block carries a single fixed unitary, so each problem only demands the correction of one to three specific errors rather than arbitrary noise on the block.

\subsubsection*{\ul{\it Family 10: Dephasing on groups of levels}}

Every new error in this class of problems is a projector $P_T = \sum_{x \in T} \ket{x} \bra{x}$ onto a random collection $T$ of computational basis states, on $n_0 = 11$ to $n_0 = 14$ qubits and with $K = 16$ to $K = 64$. This is a simple model of dephasing which distinguishes groups of levels: a random phase on each group, shared by all of its levels, is such a combination of projectors. We assume that the existing code corrects an old set of projectors, but not the new ones. A code supported inside of a single group $S$, however, sees every error and every product of two errors as either zero or the identity:
\begin{align}\label{app:dephasing_eqn}
    V^\dagger P_T^\dagger P_{T'} V = V^\dagger P_{T \cap T'} V = \begin{cases} I_K \, , & S \subseteq T \cap T' \, , \\ 0 \, , & S \cap T \cap T' = \emptyset \end{cases} \, .
\end{align}
Thus the code satisfies (\ref{eq:KN}) automatically, as a decoherence-free subspace of this noise \cite{Lidar_1998_DFS}. The problems are built so that only one group, with $K + 4$ states, is large enough to hold the code.

Problems in this family are often susceptible to the heuristic of Method 4 (see Appendix \ref{app:smaller}), which seeks errors that are diagonal in the computational basis; projectors offer an example of errors with this structure. When successful, this shortcut allows a more efficient solution than a direct search over all isometries, which must instead find a code by minimization alone, from generic starts and against all $M^2$ ordered pairs of a long error list.
This part of the benchmark represents more of a toy example than a realistic hardware result, since random groups of basis states describe no particular device.

\subsubsection*{\ul{\it Family 11: Large Clifford codes}}

In this family, each old code is a stabilizer code which is given as a random Clifford encoding circuit $U$ on $n_0 = 12$ to $n_0 = 32$ qubits (the second allowed input format for our algorithm, as described in Appendix \ref{app:implementation}). The circuit maps $k = 1$ or $k = 2$ logical inputs and $n_0 - k$ helper inputs in the state $\ket{0}$ to the code, and every error is chosen on these inputs as a short Pauli string $\tilde{E}$ and then pushed through the circuit as
\begin{align}\label{app:pauli_push_through}
    V_0 = U \left( I_K \otimes \ket{0}^{\otimes ( n_0 - k) } \right) \, , \qquad E = U \tilde{E} U^\dagger \, , 
\end{align}
with $K = 2^k$. Because $U$ is a Clifford circuit, $E$ is again a Pauli string up to a phase, but one typically spread over many physical qubits. With two logical qubits, one new error is a fixed combination of two such strings. Pauli strings are stored as bit strings \cite{Aaronson_2004_CHP}, so no problem in this family requires the explicit construction of a matrix.

Because this class of problems focuses on circuit inputs, it is most amenable to Method 5 (see Appendix \ref{app:smaller}). This heuristic pulls the errors back through $U$, so that they again become short, and then attempts to edit the input state only on the few wires that the harmful pullbacks touch. In contrast, a direct minimization of Knill-Laflamme loss would need to hold the code as a $2^n \times K$ array, which would take approximately 137 GB at $n = 32$ even for $K = 2$. The Stiefel manifold search \cite{Du_2025_KLcoeff} of Table~\ref{tab:comparison} runs out of memory from 20 qubits on, so those problems count as unsolved for it. This family demonstrates that the algorithm scales to 32 qubits when the code has a compact description. However, we note that the errors in these examples were chosen in a specific way -- i.e. short Pauli strings pushed through the circuit -- and that a generic large code that one encounters in practice may not have this structure and consequently need not be so kind to the search.

\newpage

\bibliographystyle{JHEP}
\bibliography{main}
\end{document}